\documentclass[conference]{IEEEtran}
\IEEEoverridecommandlockouts

\usepackage{cite}
\usepackage{amsmath,amssymb,amsfonts}
\usepackage{algorithmic}
\usepackage{graphicx}
\usepackage{textcomp}
\usepackage{xcolor}
\usepackage{booktabs}
\usepackage{multirow}
\usepackage{url}
\usepackage[hidelinks]{hyperref}
\usepackage{microtype}

\def\BibTeX{{\rm B\kern-.05em{\sc i\kern-.025em b}\kern-.08em
    T\kern-.1667em\lower.7ex\hbox{E}\kern-.125emX}}

\begin{document}
\bstctlcite{IEEEexample:BSTcontrol}

\title{Big Data Architecture for Large Organizations:\\ Incorporating Generative AI and Agentic AI}

\author{\IEEEauthorblockN{Fathima Nuzla Ismail}
\IEEEauthorblockA{\textit{John W. Deming Department of Medicine – Gastroenterology} \\
\textit{Tulane University School of Medicine}\\
New Orleans, LA, USA }
\and
\IEEEauthorblockN{Shanika Amarasoma}
\IEEEauthorblockA{\textit{Independent Researcher} \\
\textit{AI \& Advanced Analytics}\\
Colombo, Sri Lanka }
\and
\IEEEauthorblockN{Abira Sengupta}
\IEEEauthorblockA{\textit{School of Computing} \\
\textit{University of Otago}\\
Dunedin, New Zealand }
}

\maketitle

\begin{abstract} The exponential growth of big data continues to transform how large organisations leverage information to drive innovation, optimise processes, and preserve competitive advantage. Managing and extracting insights from vast, heterogeneous data sources requires a scalable, secure, and well-integrated architecture. This paper presents a state-of-the-art big data framework that corresponds to organisational objectives while ensuring flexibility, scalability, and governance. The architecture introduces two foundational advances over prior work \cite{IsmailBigData2025}: a dedicated Agentic AI layer supporting multi-agent orchestration, tool registries based on the Model Context Protocol (MCP), agent memory systems, and Human-In-The-Loop (HITL) controls; and an expanded AI infrastructure tier that unifies classical Machine Learning Operations (MLOps) with Large Language Model Operations (LLMOps), vector and knowledge stores, and a multi-provider AI gateway. Additional updates include formal Data Contracts within the Data Ocean layer, a restructured AI Trust, Governance and Security layer with agent audit trails and responsible AI dashboards, and a consolidated Analytics and Business Intelligence tier augmented by agentic analytics capabilities. Cloud-based implementations across Google Cloud, AWS, and Microsoft Azure are analysed. The paper also examines recent advancements, including foundation model diversification and capability, Generative AI, data mesh, and the Data Ocean paradigm. The framework is evaluated through a scenario-based methodology on a simulated large-organisation reference workload, comprising an analytical cost model built from published cloud list prices, a latency and throughput analysis of the retrieval-augmented and agentic request paths, a Responsible-AI governance scorecard, and a weighted multi-criteria comparison of the three cloud realisations; model routing and prompt caching through the AI Gateway reduce modelled total cost by 48--59\% and storage tiering separately cuts the storage line by about 70\%, provided routed models meet a task-quality floor that is stated but not measured. The evaluation model is released for reproducibility.
\end{abstract}


\section{Introduction}\label{sec:introduction}

The way large companies make decisions and compete in data-driven markets has changed dramatically as data's explosive growth has changed the landscape. Big data's volume, velocity, and variety make it more complex while also providing new capabilities. But obtaining these benefits requires a sophisticated architecture that accounts for integration, scalability, security, and governance.

Two convergent forces have altered the big data world since the release of our previous architecture \cite{IsmailBigData2025}. First, foundation models, retrieval-augmented generation (RAG) pipelines, and multimodal capabilities are now directly integrated into enterprise data operations as Generative AI (GenAI) transitions from experimental to production implementation at scale. Second, and more recently, Agentic AI systems have become a qualitatively different architecture concern. In these systems, AI models autonomously plan, use tools, and execute multi-step workflows. In contrast to passive inference, agentic systems require specialised orchestration, audit, and governance infrastructure that were absent from earlier designs for communicating with external Application Programming Interfaces (APIs), spawning sub-agents, maintaining persistent memory, and making consequential decisions.

Vector databases have evolved into first-class infrastructure for RAG and semantic search workloads, Data Contracts have become a production requirement for enforcing schema agreements and service-level obligations between data producers and consumers, and the Data Mesh paradigm~\cite{machado2022data} has gained popularity for decentralised domain control. Simultaneously, the foundation model ecosystem has seen significant diversity, with a growing number of efficiency-optimised and open-weight models reducing barriers to AI deployment on-premises and across many clouds \cite{grogan2026end}.

This study presents a fully updated big data architecture that accounts for all these progressions. The improved framework adds a new Agentic AI layer, reorganises the AI and ML infrastructure tier, expands the Data Ocean layer with Data Contracts, and strengthens governance to address LLM-specific risks such as prompt injection, hallucinations, and agent audit trails, whilst maintaining the tried-and-true layered structure of our earlier work. In light of contemporary AI and data tooling, cloud-based deployments spanning Google Cloud, AWS, and Microsoft Azure are reexamined. Model routing~\cite{chen2023frugalgpt,ong2025routellm}, prompt caching, and storage tiering are established techniques that we do not claim as novel. Our contribution is architectural: these mechanisms, with MCP tool access, HITL approval, and agent audit, become first-class layers with explicit interfaces, and the layers fix the order of access. Models read data only through contract-checked data products, and agents reach tools only through the Tool Registry, the AI Gateway, and the HITL gate. A reproducible analytical model attributes cost, latency, and residual agent risk to each layer (Section~\ref{sec:evaluation}), and Section~\ref{ssec:related} compares the design with existing reference architectures. The design targets organisations with many data domains, $10^5$--$10^6$ LLM requests/day, and regulated decisions (e.g.\ banking, healthcare, retail, telecommunications), where agent actions must be auditable.

\begin{figure*}[t!]
\centering
\includegraphics[width=0.7\textwidth]{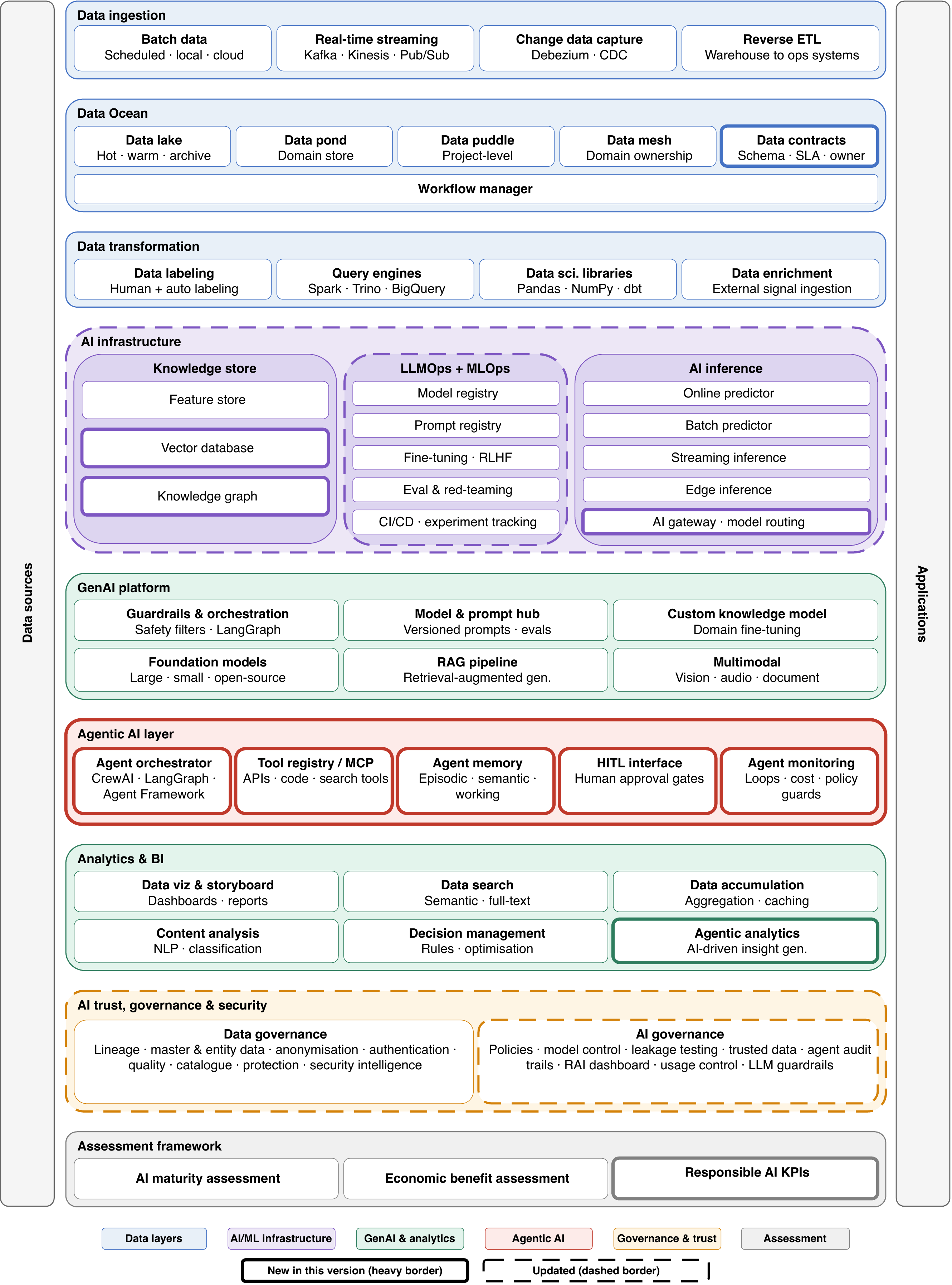}
\caption{Functional Architecture. Heavy borders mark components that are new in this version, and dashed borders mark components updated from~\cite{IsmailBigData2025}; the rest are retained.}\label{functional}
\end{figure*}

\section{Methodology}\label{sec:methodology}

Requirements analysis, architectural design, case study validation, framework implementation, and continual optimisation comprise the five steps of the technique. The most important step for practitioners executing IT blueprints in large businesses is the architectural design stage, which is the subject of this paper. Quantitative and qualitative assessments are integrated at every level to address security, governance, scalability, and integration.

\subsection{Requirements Analysis}
The first phase of requirements analysis is a thorough assessment of each organisation's technology environment, focusing on data sources, volumes, diversity, processing speed, and intended data utilisation. Stakeholder surveys and interviews are conducted in addition to an evaluation of the existing data infrastructure. Particular attention is paid to scalability, real-time processing, privacy, security, and regulatory compliance all of which are critical in big data situations. For this updated architecture, additional requirements were discovered for foundation model selection strategy, multi-cloud AI cost optimisation, Agentic workflow governance, and LLM life-cycle management.

\subsection{Architectural Design}\label{ssec:design}
Based on the requirements, a high-level functional blueprint is developed, comprising the following data layers and key components. A detailed functional breakdown of each layer and its sub-components is provided in Fig.~\ref{functional}. Each new component answers a requirement above: multi-model inference cost (AI Gateway), retrieval (Knowledge Store), producer--consumer schema drift (Data Contracts), and agent governance (HITL, audit trails, monitoring). Layers are ordered so that models reach data only through contract-checked data products and agents reach tools only through the Tool Registry, Gateway, and HITL gate. Relative to~\cite{IsmailBigData2025}, the Agentic AI layer is new, the AI Infrastructure and AI Trust layers are restructured, and the other layers are retained with new sub-components such as Data Contracts and Agentic Analytics.

\subsubsection{Data Source Layer} Accepts structured, semi-structured, and unstructured data from various sources including databases, Internet-of-Things (IoT) devices, social media, logs, audio/video streams, documents for RAG ingestion, and synthetic data generated by generative models using batch processing and real-time streaming for flexibility.

\subsubsection{Data Ingestion Layer} includes Change Data Capture (CDC), real-time streaming through platforms like Apache Kafka, Amazon Kinesis, and Google Pub/Sub, and Extract-Transform-Load (ETL) pipelines. Processed data from the warehouse can be returned to operational systems for activation through reverse ETL. When combined, these approaches ensure the architecture supports both event-driven, real-time requirements and historical batch workloads.

\subsubsection{Data Ocean Layer} incorporates the entire hierarchy of data storage Data Puddle, Data Pond, Data Lake, and Data Ocean into a domain-based ownership model known as Data Mesh \cite{machado2022data}. To enforce schema agreements, Service Level Agreements (SLAs), and ownership metadata between data producers and consumers all essential for production-grade data mesh deployments this revision introduces Data Contracts as a formal infrastructure component \cite{khatun2024understanding}.

\subsubsection{Data Transformation Layer} Supports both batch and real-time processing, including transformation, cleaning, aggregation, supervised learning data labelling, and data enrichment with external signals, while maintaining data governance and quality.

\subsubsection{AI Infrastructure Layer} This consolidated tier replaces the former separate Low Code ML, Dev Environment, and AI Ops layers, indicating the maturation of these capabilities into unified MLOps platforms \cite{manchana2024power}. It comprises three parallel sub-components:
\begin{enumerate}
    \item A Knowledge Store unifying the Feature Store for classical ML, a Vector Database for RAG and semantic search workloads, and a Knowledge Graph for structured agent reasoning.
    \item LLMOps + MLOps supplying a unified model registry, prompt registry, fine-tuning and Reinforcement Learning from Human Feedback (RLHF) pipelines, automated evaluation and red-teaming, experiment tracking, and Continuous Integration/Continuous Deployment or Delivery (CI/CD).
    \item AI Inference covering online prediction, batch prediction, streaming inference, edge inference, and a centralised AI Gateway for multi-provider routing, rate limiting, and cost management across both proprietary and open-weight base models.
\end{enumerate}

\subsubsection{GenAI Platform Layer} Provides the infrastructure for deploying and operating foundation models in production. Sub-components include a Guardrails and Orchestration layer (safety filters, output validation), a Model and Prompt Hub (versioned prompts, A/B evaluation), Custom Knowledge Models (domain fine-tuning), a RAG pipeline, multimodal processing (vision, audio, document), and access to a diverse portfolio of large and small foundation models from multiple providers.

\subsubsection{Agentic AI Layer} This layer is the primary architectural update of the present revision. The key update is the introduction of agentic AI systems, which differ from passive inference by autonomously planning, using tools, and executing multi-step workflows \cite{collaco2026role}. The update includes five main components: an Agent Orchestrator supporting frameworks such as CrewAI, LangGraph, and Microsoft Agent Framework for multi-agent coordination; a Tool Registry implementing the Model Context Protocol (MCP) to catalogue APIs, code execution environments, search, and database tools available to agents; an Agent Memory Manager providing episodic, semantic, and working memory across agent sessions; a Human-in-the-Loop (HITL) Interface with approval gates and override mechanisms for consequential agentic decisions; and Agent Monitoring and Guardrails for real-time detection of runaway loops, cost overruns, and policy violations.

\subsubsection{Analytics and Business Intelligence Layer} Covers data visualisation and story-boarding, semantic and full-text data search, data accumulation, content analysis, and decision management. A new sub-component Agentic Analytics is added to represent AI-driven insight generation workflows in which agents autonomously query, analyse, and synthesise data to produce reports and recommendations \cite{bapna2025agentic}.

\subsubsection{AI Trust, Governance and Security Layer} To enable a smooth integration of data and AI elements, this layer is reorganised into two major sub-components. Data lineage, master and entity data management, data anonymisation, data authentication, data quality, data catalogue, data protection, and security intelligence are all covered under data governance. AI policies, model control, AI leakage testing, trusted data certification, agent audit trails (logging agent decisions and tool calls for compliance), a Responsible AI Dashboard for monitoring bias and fairness, AI usage control, and LLM-specific safeguards, such as prompt injection detection, are all included in AI Governance, which builds upon Data Governance.

\subsubsection{Assessment Framework} Continuous monitoring evaluates performance and ensures that governance policies are followed after deployment. The key update to the framework is the addition of three assessment dimensions: AI Maturity Assessment, Economic Benefit Assessment, and (new) Responsible AI KPIs, which now formalise measurement of fairness, transparency, and accountability objectives \cite{heger2025towards}.

\subsection{Validation and Case Study}\label{ssec:validation}
The architecture is validated through a scenario-based evaluation inspired by the Architecture Tradeoff Analysis Method (ATAM) and its economic extension, the Cost Benefit Analysis Method (CBAM)~\cite{kazman2000atam,kazman2001cbam}; unlike a full ATAM, scenarios and utility weights were set by the authors rather than elicited in a stakeholder workshop. A simulated reference workload representative of a large organisation (Section~\ref{sec:evaluation}) exercises every layer of the design under explicitly stated, reproducible assumptions. The evaluation reports four families of measurable criteria: (i)~cost efficiency, via an analytical cost model built from published cloud list prices; (ii)~performance, via an analytical latency and throughput model covering the retrieval-augmented and agentic request paths, addressing scalability, inference latency, and processing speed; (iii)~governance, via a Responsible-AI key-performance-indicator scorecard covering, among others, audit completeness and prompt-injection coverage; and (iv)~provider capability, via a weighted multi-criteria comparison of the three cloud realisations. We examine storage efficiency through a tiering ablation. For model routing, output quality is a stated constraint that we do not measure. Complementary qualitative validation structured surveys and interviews with users, data engineers, and data scientists during organisation-specific deployments forms part of the broader methodology and is pursued as ongoing work. The evaluation model is released to support reproducibility (Section~\ref{ssec:repro}).

\subsection{Continuous Monitoring and Feedback}
Continuous monitoring after deployment evaluates performance and ensures compliance with governance policies, with experiment-tracking tools providing a comprehensive summary of model metrics and artefacts in one place. Feedback gathered through monitoring informs iterative refinements, creating a feedback loop that keeps the architecture aligned with evolving organisational requirements and technological advancements. To ensure that deployed platforms meet current standards and that the benefits of implementation outweigh costs, most organisations utilise evaluation frameworks \cite{marquez2025artificial}, adaptable to each organisation's deployed frameworks and potentially including project, data quality, code quality, and responsible AI evaluations.

\section{Results}\label{sec:results}

The full-resolution per-cloud implementation diagrams (Google Cloud, AWS, and Microsoft Azure) are available in the companion repository.\footnote{\label{fn:repo}\url{https://github.com/GenomicAI/BigDataAI}}

\subsection{Google Cloud Environment}
On Google Cloud Platform,\footnote{\url{https://cloud.google.com/}} the proposed architecture is realised as detailed in the companion repository.\footnote{\url{https://github.com/GenomicAI/BigDataAI/blob/main/functional_diagram-GCP.pdf}} While a Cloud Storage and BigLake base, controlled by Dataplex (Knowledge Catalog) and Analytics Hub, comprises the Data Ocean and data mesh layer, data ingestion combines Cloud Pub/Sub and Dataflow for streaming, Datastream for change data capture, and Storage Transfer Service for batch loading. BigQuery, Dataproc, and Vertex AI Workbench power transformation and analytics. The AI infrastructure layer is anchored on Vertex AI, providing Feature Store V2, Vector Search, Model Registry, fine-tuning, evaluation, and online, batch, streaming, and edge inference endpoints, with Apigee acting as the AI gateway. The Vertex AI Model Garden (Gemini, Imagen, Llama, Claude), the Vertex AI RAG Engine, and Model Armor for guardrails are all utilised by the GenAI platform. Agent Runtime and the Agent Development Kit provide agentic capabilities; tool integration, memory, and observability are supported by function-calling tools (which replace Vertex AI Extensions, retiring in November 2026), Agent Platform Memory Bank, and Cloud Trace. Analytics, search, and agentic insights are covered by Looker, Vertex AI Search, and Gemini in BigQuery; data and AI governance are covered by Dataplex, Sensitive Data Protection, Cloud KMS, IAM, and Vertex AI Model Cards. Vertex AI Model Monitoring, Cloud Billing, and the Google Cloud Well-Architected Framework are used to track maturity, cost, and responsible AI KPIs. Vertex AI became the Gemini Enterprise Agent Platform in April 2026; we keep the Vertex AI names.

\subsection{Amazon Web Services (AWS) Environment}
On Amazon Web Services,\footnote{\url{https://docs.aws.amazon.com/}} the proposed architecture is realised as detailed in the companion repository.\footnote{\url{https://github.com/GenomicAI/BigDataAI/blob/main/functional_diagram-AWS.pdf}} Data ingestion combines Amazon Kinesis Data Streams and MSK for streaming, AWS DMS and Zero-ETL for change data capture, and AWS DataSync with Transfer Family for batch loads, while an Amazon S3 and Lake Formation foundation, governed by Amazon DataZone and the Glue Data Catalogue, forms the Data Ocean and data mesh layer. Transformation and analytics are powered by Amazon Athena, EMR, and Amazon SageMaker Studio. The AI infrastructure layer is anchored on SageMaker, providing Feature Store, OpenSearch, and Aurora pgvector for vector retrieval; Model Registry; fine-tuning; evaluation; and real-time, batch, streaming, and edge inference endpoints, with Amazon Bedrock and API Gateway acting as the AI gateway. The GenAI platform leverages Amazon Bedrock and SageMaker JumpStart (Claude, Llama, Titan, Nova, Mistral), Bedrock Knowledge Bases for RAG, and Bedrock Guardrails. Agentic capabilities are delivered through Amazon Bedrock AgentCore, with AgentCore Gateway, Memory, and Observability supporting tool integration, memory, and monitoring. AWS Quick Sight and AWS Quick cover analytics and agentic insights, and Bedrock Managed Knowledge Base covers search, while DataZone, Macie, KMS, IAM, CloudTrail and SageMaker Model Cards address data and AI governance. Maturity, cost and responsible AI KPIs are tracked using the AWS Well-Architected Framework (ML Lens), Cost Explorer and CloudWatch. Bedrock Agents Classic, Kendra, SageMaker Clarify, and Model Monitor entered maintenance in June 2026, so we use AWS's recommended successors.

\subsection{Microsoft Azure Environment}
On Microsoft Azure,\footnote{\url{https://learn.microsoft.com/en-us/azure/}} the proposed architecture is realised as detailed in the companion repository.\footnote{\url{https://github.com/GenomicAI/BigDataAI/blob/main/functional_diagram-azure.pdf}} Data ingestion combines Azure Event Hubs and Stream Analytics for streaming, Data Factory CDC and Fabric Mirroring for change data capture, and Azure Data Factory with AzCopy for batch loads, while an ADLS Gen2 and Fabric OneLake foundation, governed by Microsoft Purview and Fabric Domains, forms the Data Ocean and data mesh layer. Transformation and analytics are powered by Azure Synapse, Databricks, and Azure Machine Learning Studio. The AI infrastructure layer is anchored on Azure ML and Microsoft Foundry, providing Feature Store, Azure AI Search and Cosmos DB for vector retrieval, Model Registry, fine-tuning, evaluation, and online, batch, streaming, and edge inference endpoints, with Azure API Management AI Gateway acting as the AI gateway. The GenAI platform leverages Azure OpenAI Service and the Microsoft Foundry Model Catalogue (GPT, Phi, Llama, Mistral, DeepSeek), Azure AI Search "On Your Data" for RAG, and Azure AI Content Safety for guardrails. Agentic capabilities are delivered through the Foundry Agent Service, Microsoft Agent Framework (which converges Semantic Kernel and AutoGen), and Copilot Studio, with Foundry Tools, Cosmos DB, and Application Insights supporting tool integration, memory, and observability. Power BI, Azure AI Search and Copilot in Power BI cover analytics, search and agentic insights, while Purview, Microsoft Defender for Cloud, Key Vault, Entra ID and the Responsible AI dashboard address data and AI governance. Maturity, cost and responsible-AI KPIs are tracked using Azure Well-Architected Framework, Microsoft Cost Management and Azure Monitor. Azure AI Foundry is now Microsoft Foundry.

\section{Evaluation}\label{sec:evaluation}

This section operationalises the validation outlined in Section~\ref{ssec:validation}. It applies a scenario-based architecture-evaluation methodology drawing on the Architecture Tradeoff Analysis Method (ATAM) and its economic extension, the Cost Benefit Analysis Method (CBAM)~\cite{kazman2000atam,kazman2001cbam} to a simulated reference workload representative of a large organisation. All parameters, unit prices, and scripts are disclosed so that the results are fully reproducible (Section~\ref{ssec:repro}). We emphasise that the cost and latency figures are model-based estimates derived from published rates and typical component latencies not measured production bills and we report a sensitivity and threats-to-validity analysis accordingly.

\subsection{Reference Workload and Evaluation Criteria}
Table~\ref{tab:workload} defines the reference workload $R$, a synthetic but realistic profile for a large enterprise operating the proposed architecture across eight data-mesh domains. The workload exercises every layer: a tiered 5\,PB Data Ocean, high-volume streaming and batch ingestion, an enterprise retrieval-augmented (RAG) GenAI assistant, and an Agentic AI tier executing multi-step analytical workflows. All monetary figures use a 30-day month and US-region list prices.

\begin{table}[t!]
\centering
\caption{Reference workload $R$ (parameters disclosed for reproducibility).}\label{tab:workload}
\begin{tabular}{@{}ll@{}}
\toprule
Parameter & Value \\
\midrule
Data-mesh domains & 8 \\
Data Ocean (tiered) & 5\,PB (0.5 hot / 1.5 warm / 3.0 archive) \\
Daily ingestion & 50\,TB/day (stream + batch) \\
RAG/GenAI queries & 1.0\,M/day; 4{,}000 in / 600 out tokens \\
Agentic tasks & 100\,k/day; 6 sequential model calls each \\
Tokens per agent call & 4{,}000 in / 600 out (no context growth) \\
Vector index & 500\,M vectors \\
Billing basis & 30-day month, US-region on-demand list \\
\bottomrule
\end{tabular}
\end{table}

\subsection{Cost Modelling}
The cost model aggregates monthly expenditure across six line items using published US-region on-demand list prices (mid-2026): tiered object storage~\cite{aws_s3_pricing,gcp_storage_pricing,azure_storage_pricing}; ingestion, transformation and warehouse compute; AI retrieval infrastructure (embeddings and vector store); governance and observability tooling; GenAI/RAG inference; and Agentic AI inference~\cite{aws_bedrock_pricing,gcp_vertex_pricing,azure_openai_pricing}. Foundation-model inference is priced per million tokens. Because each agentic task issues several sequential model calls, agentic token consumption is amplified relative to a single RAG query; consistent with the multi-call structure of agentic workflows~\cite{abou2025agentic}, we apply an amplification factor of six. Flagship/small models and \$/M input/output prices are Claude Sonnet~4.5 (3/15) and Haiku~4.5 (1/5) on AWS (us-east-1), Gemini~2.5 Pro (1.25/10) and Flash (0.30/2.50) on GCP (us-central1), and GPT-4o (2.50/10) and GPT-4o mini (0.15/0.60) on Azure (West US~2); cached input costs 0.1$\times$ the input price on AWS and GCP and 0.5$\times$ on Azure. Hot/warm/archive storage (\$/GB-month, first volume tier) is S3 Standard/Standard-IA/Deep Archive 0.023/0.0125/0.00099, Cloud Storage Standard/Nearline/Archive 0.020/0.010/0.0012, and ADLS Gen2 Hot/Cool/Archive 0.0184/0.010/0.00099. Ingestion, retrieval, and governance lines are top-down allowances sized for workload~$R$, not built from unit prices. They are the same in both configurations because routing and caching change only inference tokens, and tiering changes only the storage line.

We contrast two configurations. The \emph{baseline} routes every request to a flagship reasoning model with no caching. The \emph{architecture-optimised} configuration exploits three mechanisms that are first-class components of the proposed design: (a)~the multi-provider AI Gateway routes the majority of requests to a cost-optimised small model, reserving the flagship model for complex reasoning (80\% small / 20\% flagship for RAG; 50/50 for agents); (b)~prompt caching reuses static system and context tokens (half of input tokens at the cached-input rate); and (c)~lifecycle-based storage tiering places cold data in archive classes. Table~\ref{tab:cost} reports the results and an ablation that applies each lever alone. Tiering is the same in both totals, so we assess it separately against an untiered (all-hot) layout.

\begin{table*}[t!]
\centering
\caption{Modelled monthly cost (USD) for workload $R$ under the baseline and architecture-optimised configurations. Figures use published on-demand list prices and are estimates, not measured bills. The last row gives the untiered storage cost and tiering's reduction of it; tiering is excluded from the total cost reduction. Row basis: L, list price $\times$ modelled volume; A, top-down allowance; T, total or derived value. No value is measured.}\label{tab:cost}
\begin{tabular}{@{}lrrr@{}}
\toprule
Line item (monthly) & AWS & GCP & Azure \\
\midrule
Data Ocean storage (tiered)\textsuperscript{L} & 33{,}220 & 28{,}600 & 27{,}170 \\
Ingestion \& transformation\textsuperscript{A} & 75{,}000 & 70{,}000 & 72{,}000 \\
AI retrieval infra.\ (embed.\ + vector)\textsuperscript{A} & 32{,}000 & 30{,}000 & 31{,}000 \\
Governance \& observability\textsuperscript{A} & 18{,}000 & 17{,}000 & 18{,}000 \\
GenAI/RAG inference baseline\textsuperscript{L} & 630{,}000 & 330{,}000 & 480{,}000 \\
Agentic inference baseline\textsuperscript{L} & 378{,}000 & 198{,}000 & 288{,}000 \\
\textbf{Total baseline}\textsuperscript{T} & \textbf{1{,}166{,}220} & \textbf{673{,}600} & \textbf{916{,}170} \\
\midrule
GenAI/RAG inference optimised\textsuperscript{L} & 218{,}400 & 104{,}340 & 100{,}440 \\
Agentic inference optimised\textsuperscript{L} & 187{,}200 & 98{,}190 & 128{,}790 \\
\textbf{Total optimised}\textsuperscript{T} & \textbf{563{,}820} & \textbf{348{,}130} & \textbf{377{,}400} \\
\midrule
\textbf{Total cost reduction}\textsuperscript{T} & \textbf{51.7\%} & \textbf{48.3\%} & \textbf{58.8\%} \\
\midrule
\emph{Ablation (total; reduction vs.\ baseline)} & & & \\
Caching only (flagship model)\textsuperscript{T} & 907{,}020 (22.2\%) & 565{,}600 (16.0\%) & 796{,}170 (13.1\%) \\
Routing only (no caching)\textsuperscript{T} & 704{,}220 (39.6\%) & 399{,}700 (40.7\%) & 419{,}850 (54.2\%) \\
Storage untiered (all hot) $\rightarrow$ tiered\textsuperscript{L} & 115{,}000 (71.1\%) & 100{,}000 (71.4\%) & 92{,}000 (70.5\%) \\
\bottomrule
\end{tabular}
\end{table*}

The optimised configuration reduces total modelled monthly cost by 48--59\% across providers (inference-only by 60--70\%). The ablation attributes this entirely to the inference levers: routing alone saves 40--54\% and caching alone 13--22\%, and against a flagship-with-caching baseline routing still saves 38--53\%. Tiering, identical in both totals, separately cuts the storage line by $\sim$70\% (7--10\% of an untiered total). Inference dominates the bill, so model selection (the Gateway lever) is the single largest cost driver, in agreement with the CBAM principle that economically significant architectural decisions should be made explicit~\cite{kazman2001cbam}. A routed split is admissible only if it meets a quality floor, such as $\geq$95\% of the flagship's score on the organisation's held-out evaluation set (via the Model and Prompt Hub's A/B evaluation). Published routers report over $2\times$~\cite{ong2025routellm} and up to 98\%~\cite{chen2023frugalgpt} cost reduction at matched quality on their own benchmarks, which may not carry over; we do not measure quality or task completion. Moving 10 points of traffic to the flagship raises optimised inference cost by 12--27\%. If agent context grows by 1{,}000 uncached tokens per step, the baseline agentic bill rises 28--39\% but the total reduction is still 47.5--57.5\%; 10\% agent retries change it by under 0.3 points. Halving or doubling the three allowance lines moves the total reduction to 53--63\% or 41--52\%. If a share $e$ of routed calls fails the quality floor and is re-run on the flagship, so that both calls are paid for, the reduction falls to 44--54\% at $e=10\%$ and 40--49\% at $e=20\%$, and routing beats the cached flagship until $e$ reaches 67--94\%. Detecting such failures needs an online quality check, whose cost is not modelled.

\subsection{Latency and Workload Analysis}
End-to-end (E2E) request latency of the retrieval-augmented path~\cite{lewis2020rag} is decomposed into standard serving metrics: a retrieval block (query embedding, approximate-nearest-neighbour vector search, re-ranking, and gateway overhead), the time-to-first-token (TTFT, dominated by prefill of the retrieved context), and generation time (output tokens multiplied by the per-token decode time)~\cite{zhong2024distserve}. Table~\ref{tab:latency} lists assumed component budgets for managed services and for flagship versus cost-optimised models (decode at 60 and 150 tokens/s, treated as deterministic). Totals sum the stage budgets. Summed P95s equal the end-to-end P95 only if stage latencies are comonotonic and otherwise usually overestimate it, so the table is an illustrative budget rather than a predicted distribution.

\begin{table}[t!]
\centering
\caption{Illustrative latency budget for the RAG and agentic request paths (representative component latencies; totals are sums of stage budgets). A, assumed budget; T, sum of assumed budgets. No value is measured.}\label{tab:latency}
\begin{tabular}{@{}lrr@{}}
\toprule
Stage & P50 & P95 \\
\midrule
Query embedding\textsuperscript{A} & 15\,ms & 30\,ms \\
Vector ANN search (500\,M)\textsuperscript{A} & 25\,ms & 60\,ms \\
Re-ranking (cross-encoder)\textsuperscript{A} & 40\,ms & 90\,ms \\
AI Gateway + network\textsuperscript{A} & 30\,ms & 70\,ms \\
Prefill / TTFT ($\sim$4k input)\textsuperscript{A} & 400\,ms & 900\,ms \\
\textbf{Time-to-first-token}\textsuperscript{T} & \textbf{0.51\,s} & \textbf{1.15\,s} \\
Generation (flagship, 600 tok)\textsuperscript{A} & 10.0\,s & 10.0\,s \\
\textbf{RAG E2E (flagship)}\textsuperscript{T} & \textbf{10.5\,s} & \textbf{11.2\,s} \\
\textbf{RAG E2E (cost-optimised)}\textsuperscript{T} & \textbf{4.5\,s} & \textbf{5.2\,s} \\
Agent step: TTFT + mean generation\textsuperscript{T} & 7.51\,s & 8.15\,s \\
Agent step: tool invocation\textsuperscript{A} & 0.50\,s & 4.00\,s \\
\textbf{Agentic workflow E2E (6 steps)}\textsuperscript{T} & \textbf{48.1\,s} & \textbf{72.9\,s} \\
\bottomrule
\end{tabular}
\end{table}

For the interactive RAG path, modelled TTFT is $\sim$0.51\,s (P50) and $\sim$1.15\,s (P95) within the responsiveness band for streamed interfaces while full-answer E2E ranges from $\sim$4.5\,s on a cost-optimised model to $\sim$10.5\,s on a flagship model, since generation dominates and scales linearly with output length and inversely with model speed. A six-step agentic workflow, in which each step performs reasoning plus tool execution, accumulates to $\sim$48\,s (P50) and $\sim$73\,s (P95), quantifying the latency premium of autonomy and motivating the HITL approval gates and runaway-loop guardrails in the Agentic layer. Each step is one model call (TTFT plus the expected 7.0\,s generation at the 50/50 routing mix) and one tool call budgeted at 0.5/4.0\,s (P50/P95). Because inference endpoints are stateless, throughput scales horizontally: at a sustained $\sim$8 requests/s per replica, 10/50/200 replicas serve approximately 6.9/34.6/138.2 million requests per day, while storage and ingestion scale independently per data-mesh domain. We assume, but have not benchmarked, 8 requests/s per replica. By Little's law this means $\sim$36 concurrent streams at the small model's 4.5\,s (84 at the flagship's 10.5\,s), or 4{,}800 decode and 32{,}000 prefill tokens/s per replica, which we assume for a compact open-weight model with continuous batching on one 8$\times$80\,GB GPU node (managed APIs are limited by token quotas instead). The replica counts are therefore capacity-planning arithmetic and do not demonstrate scalability. Routing latency-sensitive requests to faster small models therefore reduces cost and latency simultaneously.

\subsection{Governance and Responsible-AI Metrics}
The Assessment Framework (Section~\ref{sec:methodology}) operationalises governance through measurable KPIs. Table~\ref{tab:gov} defines the metric set, a target threshold, and the native managed service that emits each signal in every cloud. The table shows only (i)~\emph{availability}: every provider has a native candidate service for all twelve capabilities. It does not measure (ii)~\emph{integration coverage}, illustrated by the scenario below, or (iii)~\emph{control effectiveness}, so its targets are acceptance thresholds. Effectiveness needs defined test sets, e.g.\ the prompt-injection detection rate on a held-out attack set such as~\cite{liu2024promptinjection} with the false-positive rate on benign traffic, and PII recall on a labelled domain corpus with seeded identifiers.

\textit{End-to-end agent scenario.} A finance analyst asks an agent to explain a month-end revenue variance. The request enters through the AI Gateway, and the agent acts under the analyst's delegated identity, scoped by IAM to finance data products. The MCP Tool Registry gives it read-only query tools and one write tool, a partition backfill, flagged as consequential. A Data Contract check finds a type change in an upstream feed and quarantines the partition, so the drift stays out of the report. The HITL gate sends the agent's proposed backfill to the domain data owner, and it runs only after approval. The audit trail records the prompts, tool calls, contract result, approval, and model version. If a tool times out, the agent retries once; if the task reaches its step or cost cap, the monitor stops it and escalates; if approval is denied, the task ends with a read-only report. Without contracts, HITL, and audit, agents would have to be read-only. With them, bounded write actions become possible; that is the design decision the agent layer changes.

\textit{Agent risks and a control simulation.} Agents that act can call tools they should not~\cite{owasp2025llm}, follow instructions injected through retrieved content~\cite{liu2024promptinjection,debenedetti2024agentdojo}, or put sensitive data in an answer, and approvers can pass harmful actions through fatigue or automation bias~\cite{parasuraman2010complacency}. The design counters these with the registry allow-list and scoped identity, gateway injection screening, output DLP, the HITL gate, and audit records reconciled against gateway logs. The released model replays $10^6$ harmful attempts (equal shares of unregistered tools, out-of-scope writes, in-scope consequential writes, and sensitive data in answers) through each control stack, with detector recall at the Table~\ref{tab:gov} targets. Per 10{,}000 attempts, the allow-list and scoped identity leave 4{,}993; HITL leaves 2{,}621 if approvers pass 5\% of harmful actions; DLP cuts this to 176 and injection screening to 9 (4 and 28 at 1\% and 20\% approver error). At 5\% error, most of the residual is approved in-scope writes, which an allow-list cannot stop. Reconciliation finds 99\% of dropped audit records when audit and gateway logs fail independently and 50\% when they share a pipeline, so the audit trail needs its own path. If 10\% of tasks propose a consequential write, HITL needs 10{,}000 approvals (83 reviewer-hours) a day, an argument for risk-tiered approval. The simulation checks control logic under assumed rates. Testing deployed controls needs attack benchmarks such as~\cite{debenedetti2024agentdojo} run against each provider's guardrails, and studies of real approvers.

\begin{table*}[t!]
\centering
\caption{Governance and Responsible-AI KPI scorecard, with the native managed service that emits each metric. Targets are acceptance thresholds. Each provider has a candidate service for all 12 KPIs; effectiveness is not measured.}\label{tab:gov}
\begin{tabular}{@{}lllll@{}}
\toprule
Governance KPI & Target & AWS & GCP & Azure \\
\midrule
Data-lineage coverage & $\geq$95\% datasets & DataZone/Glue & Dataplex & Purview \\
PII detection recall (DLP) & $\geq$98\% & Macie & Sensitive Data Protection & Purview/Defender \\
Encryption \& key mgmt & 100\% at rest & KMS & Cloud KMS & Key Vault \\
Access control (least priv.) & 100\% & IAM & IAM & Entra ID \\
Model-card completeness & 100\% prod models & SageMaker Cards & Vertex Model Cards & Foundry cards \\
Data-quality pass rate & $\geq$99\% & Glue DQ & Dataplex DQ & Purview DQ \\
Agent audit-trail completeness & $\geq$99\% decisions & AgentCore Obs.\ & Cloud Trace & App Insights \\
Prompt-injection detection & $\geq$95\% & Bedrock Guardrails & Model Armor & AI Content Safety \\
Bias / fairness monitoring & per release & Bedrock Evaluations & Vertex Monitoring & Resp.\ AI dashboard \\
Hallucination / groundedness & tracked & Bedrock eval & Vertex eval & Foundry eval \\
AI usage \& policy control & 100\% & IAM policies & Org Policy & Azure Policy \\
Cost-governance variance & $\leq$budget & Cost Explorer & Cloud Billing & Cost Management \\
\bottomrule
\end{tabular}
\end{table*}

\subsection{Structured Cloud-Provider Comparison}
Following CBAM's weighted-utility approach, Table~\ref{tab:compare} scores each provider (1--5) on the breadth and maturity of native managed services for ten architectural dimensions, with weights reflecting their relative importance to the workload. Scores are derived from the service mappings in Section~\ref{sec:results} and official vendor documentation. The authors rated them (June 2026, updated November 2026; no inter-rater validation) on a coverage rubric: 5 if every sub-component has a generally available native managed service, 4 if one relies on a preview, partner, or self-managed component, 3 if two or more do. The weighted totals are close AWS 4.42, GCP 4.35, Azure 4.15 indicating comparable service coverage rather than equivalent implementations, with differences that are workload-dependent: AWS leads on breadth and agentic tooling, GCP on integrated data-and-AI analytics, and Azure on enterprise governance and identity. Equal weights give 4.4/4.3/4.2. Labeling is now partner-only on every cloud, so each transformation score fell by one. With each weight perturbed by up to $\pm$25\% ($\pm$50\%), AWS ranks first in 97\% (81\%) of 100{,}000 draws and GCP in the rest; flat-Dirichlet weights put AWS, GCP, and Azure first in 60, 30, and 10\%. Data-heavy weightings favour GCP, governance-heavy ones Azure. Moving 3.5 points of weight from agentic AI to analytics ties AWS and GCP, so Table~\ref{tab:compare} is best read as a coverage map; ranking providers would need independent raters and measured benchmarks. The small spread reinforces the paper's cloud-agnostic stance: provider selection should follow data-residency, existing-ecosystem, and cost considerations rather than raw capability.

\begin{table*}[t!]
\centering
\caption{Weighted multi-criteria comparison of the three cloud realisations (1--5; 5 = broadest/most mature native coverage). Scores reflect platform capability from official documentation, not a runtime benchmark.}\label{tab:compare}
\begin{tabular}{@{}lrrrr@{}}
\toprule
Architectural dimension & Weight & AWS & GCP & Azure \\
\midrule
Data ingestion (CDC / stream / batch) & 0.08 & 5 & 4 & 4 \\
Data Ocean, Mesh \& Contracts & 0.12 & 4 & 5 & 4 \\
Transformation \& analytics compute & 0.10 & 3 & 4 & 3 \\
AI Infrastructure (LLMOps / inference / gateway) & 0.15 & 5 & 5 & 4 \\
GenAI platform (models / RAG / guardrails) & 0.13 & 5 & 4 & 4 \\
Agentic AI (orchestration / MCP / memory / HITL) & 0.12 & 5 & 4 & 4 \\
Analytics \& BI (incl.\ agentic analytics) & 0.08 & 4 & 5 & 5 \\
AI Trust, Governance \& Security & 0.13 & 4 & 4 & 5 \\
Cost transparency / FinOps & 0.05 & 4 & 4 & 4 \\
Reliability / Well-Architected guidance & 0.04 & 5 & 4 & 5 \\
\midrule
\textbf{Weighted total (of 5.00)} & \textbf{1.00} & \textbf{4.42} & \textbf{4.35} & \textbf{4.15} \\
\bottomrule
\end{tabular}
\end{table*}

\subsection{Reproducibility and Threats to Validity}\label{ssec:repro}
To support reproducibility, release~v1.3 of the companion repository (footnote~\ref{fn:repo}) provides \texttt{evaluation\_model.py}, a dependency-free script that regenerates every number in Section~\ref{sec:evaluation} from the assumptions of Table~\ref{tab:workload}, alongside the functional diagrams. Several threats to validity apply. First, costs use published on-demand list prices and therefore overestimate real bills, which benefit from committed-use discounts, batch tiers, and negotiated rates. The priced models are retiring: Gemini 2.5 Pro and Flash left Vertex AI on 20 October 2026, Claude Sonnet 4.5 entered Bedrock's legacy period on 8 October 2026, and GPT-4o and 4o mini leave Azure on 14 April 2027. We keep their mid-2026 prices. A uniform discount leaves every percentage saving unchanged, but a non-uniform one does not. Provider cost differences come mainly from each cloud's default model, and the 8\% GCP--Azure gap is within typical negotiated discounts, so the provider cost ranking is unreliable. Cache-write premiums and archive retrieval fees are omitted. Second, the latency figures use representative component latencies and a sequential agentic model; parallelising independent steps would reduce agentic latency. Third, the capability scores encode structured expert judgement and may shift as rapidly evolving services mature. Fourth, we did not measure output quality, task completion, or control effectiveness, and stakeholders have not validated the scenarios. No end-to-end system was built or benchmarked; the cloud realisations in Section~\ref{sec:results} are design-level service mappings. Finally, the workload is synthetic; organisations should re-parameterise the released model with their own volumes. These caveats notwithstanding, the evaluation supplies a modelled, auditable basis for organisation-specific analysis.

\section{Related Architectures and Recent Advances}

\subsection{Relation to Existing Reference Architectures}\label{ssec:related}
Cloud vendors publish reference architectures for GenAI and agent workloads, such as the AWS Generative AI Lens~\cite{aws_genai_lens}, Microsoft's baseline Foundry chat architecture~\cite{azure_baseline_chat}, and Google Cloud's agentic design patterns~\cite{gcp_agentic_patterns}. Each targets one cloud and centres on the AI workload, leaving the enterprise data platform behind it (ingestion, domain data products, contracts, tiered storage) largely out of scope. Academic reference architectures and pattern catalogues for foundation-model agents~\cite{lu2024refarch,liu2025patterns} describe agent internals such as planning, memory, and guardrails, but not the data the agent reads or what it costs to run. Our earlier blueprint~\cite{IsmailBigData2025} covered the data platform and classical ML but had no agent layer, LLMOps, or AI Gateway. The present design places models and agents inside the big data stack behind Data Contracts and the AI Gateway, fixes the path by which agents reach tools (registry, gateway, HITL), maps every layer to services on three clouds, and releases a model that attributes cost, latency, and residual agent risk to the layers. Its components are established; the contribution is their integration, which a deployment has yet to test.

\subsection{Generative AI, Agentic AI, and Model Diversification}
Diffusion models and LLMs now generate high-quality image, audio, text, and tabular data, beyond what GANs and VAEs offered, and support privacy-preserving synthetic data at scale~\cite{yang2023diffusion,kotelnikov2023tabddpm,long2024llmsynthetic}; compute cost, hallucination, and data provenance remain concerns. Agentic systems also split goals into tasks, call tools, keep memory, and coordinate with other agents~\cite{abou2025agentic}, and MCP has become the open standard for the agent-to-tool interface~\cite{li2026mcp}. Open-weight families, Mixture-of-Experts, quantisation, and distillation~\cite{hinton2015distilling} let organisations pair compact local models for latency-sensitive or data-heavy tasks with larger API models for complex reasoning behind one AI Gateway. Running open-weight models moves safety evaluation, fine-tuning provenance, licence compliance, and output monitoring to the organisation~\cite{kapoor2024open}.

\subsection{Data Mesh, Data Contracts, and the Data Ocean}
Data Mesh assigns data ownership to business domains that publish reusable data products~\cite{machado2022data}. Data Contracts make this enforceable by expressing schemas, SLAs, and ownership as code, which allows automated validation and breaking-change detection~\cite{sanderson2025data}; this design runs them as infrastructure. The Data Ocean is the last step in the progression from project-level puddles through ponds and lakes, holding raw data from all domains under an enterprise-wide mesh~\cite{blohm2024data}.

\section{Challenges and Future Work}
First, because tooling is evolving so quickly, platform suggestions need to be continuously reviewed; this blueprint should be viewed as a live reference design rather than a set specification. Second, not every organisation needs every layer and component mentioned; practitioners must carefully consider each organisation's needs and use tools appropriately. To limit operational complexity, organisations can adopt the design in stages: start with the Data Ocean and Data Contracts, the AI Gateway, guardrails, and audit logging, and add agent orchestration, memory, and agentic analytics once agent workloads reach production. Third, the architecture diagram carries no cost information. Section~\ref{sec:evaluation} adds an analytical model built on list prices and top-down allowances, but organisation-specific costing from measured usage, which matters for persistent agentic systems and varied model prices, is left for future work.

Agentic AI introduces novel governance challenges that current tooling does not fully address. Maintaining auditable records of agent decisions at scale, minimising unwanted side effects from tool use, and ensuring dependable agent behaviour are still open research issues \cite{khan2026agentic}. Autonomy adds its own risks: unauthorised tool execution, sensitive data leaking through tool outputs or answers, and oversight that fails through approval fatigue or automation bias~\cite{parasuraman2010complacency}. Section~\ref{sec:evaluation} simulates the controls for these risks but does not test them against real attacks or approvers. Systematic model selection frameworks that balance capacity, cost, data residency, and license compliance are necessary as the foundation model ecosystem becomes increasingly diverse, encompassing proprietary APIs, open-weight models, and domain-specific fine-tunes \cite{elsheikh2026privacy}. Standardised benchmarking frameworks, which are not yet widely used, are necessary for responsible AI measurement, especially for GenAI outputs like fairness, toxicity, and factual accuracy \cite{magooda2023framework}.

Future work also includes companion papers on individual tools, structured comparisons of functionally equivalent tools across the three clouds, and model-selection criteria for heterogeneous foundation-model portfolios.

\section{Conclusion}
To address the era of generative AI, agentic AI, and a diverse foundation-model ecosystem, this paper extends our previous blueprint into a fully updated big data architectural framework for large organisations that formalises Data Contracts within the Data Ocean layer, unifies LLMOps and MLOps within a consolidated AI Infrastructure tier, adds a dedicated Agentic AI layer as a first-class component, and fortifies governance against LLM- and agent-specific risks such as prompt injection, hallucination monitoring, and agent audit trails.

The contribution is a realistic, cloud-agnostic functional architecture spanning Google Cloud, AWS, and Microsoft Azure from autonomous agentic execution to raw data ingestion that organisations can adapt to their cost, scalability, and data-residency needs, in contrast to prior theoretical or platform-specific studies \cite{IsmailBigData2025}, \cite{ismail2019boundaries}. A released analytical model, which organisations can re-parameterise, attributes a modelled 48--59\% cut in total cost to gateway routing and prompt caching, provided routed models meet a task-quality floor, and a $\sim$70\% cut in the storage line to tiering. An end-to-end implementation, measured deployments, quality evaluation, control-effectiveness testing, and stakeholder validation are left for future work.

\section*{Declarations}
No funding was received for the preparation of this manuscript, and the authors declare no competing interests. Ethics approval and consent to participate are not applicable. All authors have reviewed and approved the manuscript and consent to its publication. No human-subject or proprietary data were used. The evaluation model and all its parameters are available in release~v1.3 of the companion repository (footnote~\ref{fn:repo}). All authors contributed equally to the conception, writing, revision, and approval of the manuscript.

\let\oldthebibliography\thebibliography
\renewcommand{\thebibliography}[1]{%
  \oldthebibliography{#1}%
  \setlength{\itemsep}{0pt}%
  \setlength{\parsep}{0pt}%
  \setlength{\parskip}{0pt}}
\bibliographystyle{IEEEtran}
\bibliography{references}

\end{document}